\documentclass[11pt,a4paper]{article}
\usepackage[T1]{fontenc}
\usepackage{lmodern}
\usepackage[margin=2.8cm]{geometry}
\usepackage{amsmath,amssymb,amsthm}
\usepackage{microtype,enumitem,booktabs,array,needspace,placeins}
\usepackage[font=small,labelfont=bf,labelsep=period]{caption}
\usepackage[numbers,sort&compress]{natbib}
\usepackage{xcolor}
\definecolor{linkblue}{HTML}{16588F}
\usepackage[colorlinks,allcolors=linkblue,bookmarksnumbered]{hyperref}
\usepackage[open,openlevel=1]{bookmark}

\hypersetup{
  pdftitle={A simple (2 - 1/(2m))-approximation algorithm for parallel two-stage flow shops},
  pdfsubject={Makespan minimization in parallel two-stage flow shops},
  pdfkeywords={Parallel flow shops, makespan, approximation algorithms, load balancing, Johnson's rule},
  pdfauthor={Bingchen Fan, Yicheng Pan}
}
\allowdisplaybreaks[1]
\setlist[enumerate]{leftmargin=2em,itemsep=2pt,parsep=0pt,topsep=4pt}
\renewcommand{\arraystretch}{1.14}
\newtheorem{theorem}{Theorem}
\newtheorem{lemma}{Lemma}
\newtheorem{corollary}{Corollary}
\newcounter{grmalg}
\newcommand{\OPT}{\mathrm{OPT}}
\newcommand{\paperref}[2]{\hyperref[#2]{#1~\ref*{#2}}}
\renewcommand{\eqref}[1]{\hyperref[#1]{\textup{(\ref*{#1})}}}
\newcommand{\firstcite}[1]{\phantomsection\label{first:#1}\cite{#1}}
\newcommand{\linkedbibitem}[1]{%
  \renewcommand{\bibnumfmt}[1]{\hyperref[first:#1]{[##1]}}%
  \bibitem{#1}}
\let\plainqed\qedsymbol
\newcommand{\proofreturn}[1]{\renewcommand{\qedsymbol}{\hyperref[#1]{\plainqed}}}
\newcommand{\lead}[1]{\par\medskip\noindent\textit{#1.}\enspace\ignorespaces}

\title{A simple \((2-\tfrac{1}{2m})\)-approximation algorithm\\[3pt]
  for parallel two-stage flow shops}
\author{%
  Bingchen Fan\qquad Yicheng Pan\\[3pt]
  {\normalsize Beihang University}%
}
\date{December 2026}

\makeatletter
\newcommand{\resultmark}[2]{\bookmark[level=#1,dest=\@currentHref]{#2}}
\renewcommand{\@maketitle}{
  \begin{center}
    {\LARGE\bfseries\boldmath\@title\par}
    \ifx\@author\@empty\else
      \vspace{1.1em}{\large\begin{tabular}[t]{c}\@author\end{tabular}\par}
    \fi
    \ifx\@date\@empty\else\medskip{\@date\par}\fi
  \end{center}
}
\makeatother

\begin{document}
\maketitle

\begin{abstract}
\noindent
We consider makespan minimization for \(n\) jobs on \(m\) identical parallel
two-stage flow shops, where \(m\) is part of the input. Both operations of
each job must be processed in the same shop, and the two machines in each
shop must process the jobs in the same order. We give a simple
\(O(n\log n)\)-time algorithm with an approximation guarantee of
\(2-\tfrac{1}{2m}\).
This bound is tight for every \(m\geq 3\). For two shops, the exact
worst-case approximation ratio is \(5/3\).

\end{abstract}

\section{Introduction}\label{sec:intro}

Two-machine flow shop scheduling is a classical problem in combinatorial
optimization. Each job must be processed first on one machine and then
on the other. The objective is to minimize the makespan, the time at
which the last job finishes. In 1954, Johnson~\firstcite{johnson} gave a
simple rule for finding an optimal job sequence. A natural extension
has \(m\) identical two-stage flow shops operating in parallel. A job
may be assigned to any shop, but both operations must be performed in
that shop. Both machines in a shop must process the jobs in the same order. Once the assignment is fixed, Johnson's rule gives an
optimal sequence for each shop. The central question is therefore how
to assign the jobs to the shops.

When all second-stage processing times are zero, the problem reduces to
makespan minimization on identical parallel machines. Deciding whether
the first-stage workload can be split equally between two shops is then
precisely the \textsc{Partition} problem. Thus the problem is NP-hard
even for two shops. When \(m\) is part of the input, a reduction from
\textsc{3-Partition} gives strong NP-hardness.

Zhang and van de Velde~\firstcite{zhang} gave approximation algorithms with
ratios of \(3/2\) for two shops and \(12/7\) for three shops. Both run
in \(O(n\log n)\) time. For arbitrary \(m\), Wu, Chen, and
Wang~\firstcite{wu2020} obtained a \(2+\varepsilon\) guarantee using an
approximation algorithm for identical parallel machines. Subsequently,
Wu et al.~\firstcite{wu2024} combined a greedy assignment procedure with
Johnson's rule to obtain a \(7/3\)-approximation in \(O(n\log n)\)
time. Both guarantees for arbitrary \(m\) exceed \(2\). Can a single \(O(n\log n)\)-time algorithm achieve an
approximation ratio strictly below \(2\) for each \(m\)?

A natural way to reduce the makespan is to balance the loads at both
stages. Yet the shop with the lightest load at the first stage may have
the heaviest load at the second. Our algorithm
rests on a simple observation. Sort the jobs in nonincreasing order
of first-stage processing time and divide the list into
consecutive groups of \(m\) jobs, padding the last group with zero-time
dummy jobs if necessary. Give each shop one job from each group.
Even the longest first operation in one group takes no longer than the
shortest first operation in the preceding group. Thus, if we set aside
the job a shop receives from the first group, its remaining first-stage
load is at most the first-stage load of any other shop.
\emph{Grouping alone controls the first-stage loads. We can use all
the freedom within each group to balance the second-stage loads.}

We call the resulting algorithm \emph{Grouped Reverse Matching} (GRM).
Within each group, GRM assigns jobs with longer second operations to
shops with lighter second-stage loads. It then sequences the jobs in
each shop by Johnson's rule.

\lead{Main result}
Fix \(m\) and any rule for breaking ties in processing times and loads.
For an instance \(\mathcal I\), let \(C_{\max}(\mathcal I)\) and
\(\OPT(\mathcal I)\) denote the makespan of GRM and the optimal
makespan, respectively. The worst-case approximation ratio of GRM is
\[
 R_m=\sup_{\mathcal I:\,\OPT(\mathcal I)>0}
       \frac{C_{\max}(\mathcal I)}{\OPT(\mathcal I)},
\]
where the supremum ranges over instances with \(m\) shops and any
finite number of jobs.

\begin{theorem}[{\hyperref[proof:main]{Main result}}]\label{thm:main}
\resultmark{2}{Theorem \thetheorem. Main result}
GRM runs in \(O(n\log n)\) time. Regardless of how ties are broken,
its worst-case ratio is
\[
 R_m=\begin{cases}
 1,& \mbox{\hyperref[sec:tight]{\(m=1\)}},\\[2pt]
 \dfrac{5}{3},& \mbox{\hyperref[thm:two-tight]{\(m=2\)}},\\[4pt]
 2-\dfrac{1}{2m},& \mbox{\hyperref[thm:many]{\(m\geq 3\)}}.
 \end{cases}
\]
\end{theorem}

Thus \(R_m<2\) for each fixed \(m\), although \(R_m\) tends to \(2\)
as \(m\) grows and \(\sup_{m\geq1}R_m=2\).
In \paperref{Section}{sec:algorithm} we first bound the load differences at
both stages. Averaging these bounds gives a \(2\)-approximation.
Retaining the individual shop loads improves the guarantee to
\(2-\tfrac{1}{2m}\). In \paperref{Section}{sec:tight} we show that the ratio can
come arbitrarily close to this bound for every \(m\geq3\). For two
shops, the two jobs assigned in each round form a pair. Exploiting
this pairing gives the exact ratio of \(5/3\).

\paperref{Table}{tab:comparison} compares the approximation guarantees and
running times of GRM and the algorithms discussed above.

\begin{table}[!htb]
\centering
\small
\caption{Approximation algorithms for parallel two-stage flow shops.}\label{tab:comparison}
\footnotesize
\renewcommand{\arraystretch}{1.35}
\setlength{\tabcolsep}{2pt}
\begin{tabular*}{\linewidth}{@{\extracolsep{\fill}}llcccc@{}}
\toprule
 & & \multicolumn{3}{c}{Approximation guarantee} & \\
\cmidrule(lr){3-5}
Algorithm & Assignment method & \(m=2\) & \(m=3\) & \(m\geq4\) & Running time\\
\midrule
Zhang and van de Velde (2012)~\cite{zhang} & Split a Johnson sequence & \(3/2\) & \(12/7\) & --- & \(O(n\log n)\)\\
Wu et al. (2020)~\cite{wu2020} & Parallel-machine reduction & \(2+\varepsilon\) & \(2+\varepsilon\) & \(2+\varepsilon\) & Polynomial\({}^{*}\)\\
Wu et al. (2024)~\cite{wu2024} & Greedy assignment by class & \(7/3\) & \(7/3\) & \(7/3\) & \(O(n\log n)\)\\
GRM (this paper) & \hyperref[alg:grm]{Grouped reverse matching} & \(5/3\) & \(11/6\) & \(2-\tfrac{1}{2m}\) & \(O(n\log n)\)\\
\bottomrule
\end{tabular*}
\par\medskip
\begin{minipage}{\linewidth}
\footnotesize
The dash indicates that Zhang and van de Velde~\cite{zhang} give no guarantee for this case.\\
\({}^{*}\)\,The bound in Section~3 of~\cite{wu2020} is
\(O\bigl((2n/\varepsilon)^{4/\varepsilon^2}+n\log n\bigr)\).
It is polynomial in \(n\) for each fixed \(\varepsilon>0\).
Since the exponent grows with \(1/\varepsilon\), this bound gives no
polynomial guarantee in \(1/\varepsilon\).
\end{minipage}
\end{table}

\section{Preliminaries}\label{sec:preliminaries}

\lead{Problem definition}
We are given \(m\) identical two-stage flow shops and a set
\(J=\{1,\ldots,n\}\) of jobs, where \(m,n\geq1\). All jobs are available
at time zero. Each job \(j\) must be processed on the first machine of a
shop for \(a_j\) time units and then on the second machine of the same
shop for \(b_j\) time units. The processing times \(a_j,b_j\geq0\) are
known in advance. Each machine can process at most one job at a time,
and preemption is not allowed. A job may wait between operations. The
two machines in each shop must process the jobs in the same order.

Let \(C_j\) be the completion time of the second operation of job \(j\).
The objective is to assign jobs to shops and sequence the jobs in each
shop so as to minimize the makespan \(C_{\max}=\max_{j\in J}C_j\).
We write \(\OPT\) for the optimal makespan.

\lead{Stage loads}
Let \(J_i\) be the set of jobs assigned to shop \(i\). The loads of shop
\(i\) and the average loads over all shops at the two stages are
\[
 A_i=\sum_{j\in J_i}a_j,\qquad B_i=\sum_{j\in J_i}b_j,
 \qquad\qquad
 \bar A=\frac1m\sum_{j\in J}a_j,\qquad \bar B=\frac1m\sum_{j\in J}b_j.
\]

\lead{Two lower bounds}
Let \(D\) be the larger of the two average loads and \(P\) the largest
total processing time of any job. Thus
\[
 D=\max\{\bar A,\bar B\},\qquad P=\max_{j\in J}(a_j+b_j).
\]
At each stage, some shop carries at least the average load. A job's second
operation cannot start until its first operation is complete. Hence
\begin{equation}\label{eq:lower-bounds}
 \max\{D,P\}\leq\OPT.
\end{equation}

\lead{Johnson's rule}
For a given shop, form a sequence of two consecutive blocks. The first
contains all jobs with \(a_j\leq b_j\), in nondecreasing order of \(a_j\).
The second contains the remaining jobs, in nonincreasing order of \(b_j\).
Ties within either block may be broken arbitrarily. Processing the jobs
in this order, with each operation starting as early as possible,
minimizes the completion time of the shop~\cite{johnson}.
We call any such ordering a \emph{Johnson sequence}.

\begin{lemma}[\paperref{Proof in Appendix}{app:johnson-pair}]\label{lem:johnson-pair}
\resultmark{2}{Lemma \thelemma. A property of Johnson's rule}
If job \(u\) precedes job \(v\) in a Johnson sequence, or if \(u=v\), then
\begin{equation}\label{eq:johnson-pair}
 a_u+b_v\leq P.
\end{equation}
\end{lemma}

In particular, the first operation of the earlier job and the second
operation of the later job together take at most \(P\) time units,
however far apart the two jobs are in the sequence.

\lead{Critical jobs}
Suppose shop \(i\) receives \(s\geq1\) jobs. For the moment, index these
jobs by their positions \(1,\ldots,s\) in the processing sequence.

\begin{lemma}[\paperref{Proof in Appendix}{app:line-time}]\label{lem:line-time}
\resultmark{2}{Lemma \thelemma. Completion time}
For any fixed sequence, if every operation starts as early as possible,
the completion time of shop \(i\) is
\begin{equation}\label{eq:line-time}
 T_i=\max_{1\leq j\leq s}F_j,\qquad
 F_j=\sum_{r=1}^{j}a_r+\sum_{r=j}^{s}b_r.
\end{equation}
\end{lemma}

To interpret~\eqref{eq:line-time}, cut the schedule at the instant the
second machine starts job \(j\). The first machine must have finished
jobs \(1,\ldots,j\) by then, and the second still has to process jobs
\(j,\ldots,s\). Thus \emph{every choice of \(j\) gives a lower bound on
the completion time. Choosing the first job after the second machine's
last idle period makes the bound exact.} If the second machine works
continuously once it starts, choose the first job.

We call any job \(k\) with \(F_k=T_i\) a \emph{critical job} of shop
\(i\). If there is more than one, we may choose any of them. We set
\(T_i=0\) when \(J_i=\varnothing\). The makespan is
\(C_{\max}=\max_i T_i\).

\section{Grouped Reverse Matching and its approximation guarantee}\label{sec:algorithm}

\subsection{The algorithm}\label{sec:matching}

GRM groups the jobs by their first-stage processing times. It assigns
one group per round, giving one job to each shop.

\emph{Within a group, only the second stage matters.}
At the start of a round, \(B_i\) is the sum of the second-stage
processing times of all jobs already assigned to shop \(i\). Give the
job with the longest second operation to the shop with the smallest
\(B_i\), the job with the second-longest such operation to the shop
with the next smallest \(B_i\), and so on. We call this assignment rule
\emph{reverse matching}.

\par\medskip
\noindent\begin{minipage}{\linewidth}
\small
\refstepcounter{grmalg}\label{alg:grm}
\resultmark{3}{Algorithm \thegrmalg. Grouped Reverse Matching}
\hrule height .7pt\smallskip
\noindent\textbf{Algorithm~\thegrmalg}\quad Grouped Reverse Matching (GRM)\par
\smallskip\hrule height .35pt\smallskip
\noindent\textbf{Input}\quad Jobs \(J=\{1,\ldots,n\}\) with processing times \((a_j,b_j)\) and \(m\) shops.\par
\noindent\textbf{Output}\quad A job sequence for each shop. Empty sequences may be omitted.\par
\begin{enumerate}[label=\footnotesize\arabic*,ref=\arabic*,leftmargin=2em,labelsep=.85em,topsep=5pt,itemsep=1pt]
\item\label{line:single} \textbf{if} \(n\leq m\) \textbf{then} assign job \(j\) to shop \(j\) for each \(j\) and \textbf{return} the schedule.
\item Set \(q\gets\lceil n/m\rceil\). For each shop \(i\), set \(J_i\gets\varnothing\) and \(B_i\gets0\).
\item Sort the jobs by nonincreasing \(a_j\). Append \(mq-n\) dummy jobs with processing times \((0,0)\).
\item Divide the list into consecutive groups \(G_1,\ldots,G_q\) of \(m\) jobs each.
\item \textbf{for} \(r=1,\ldots,q\) \textbf{do}
\item\label{line:sort} \hangindent=1.15em\hspace*{1.15em}Sort the shops by nondecreasing second-stage load \(B_i\).
\item \hangindent=1.15em\hspace*{1.15em}Sort the jobs in \(G_r\) by nonincreasing second-stage processing time \(b_j\).
\item \hangindent=1.15em\hspace*{1.15em}Match the jobs to the shops in the order of the two lists.
\item\label{line:update} \hangindent=1.15em\hspace*{1.15em}For each matched job \(j\) and shop \(i\), set \(J_i\gets J_i\cup\{j\}\) and \(B_i\gets B_i+b_j\).
\item \textbf{for} \(i=1,\ldots,m\) \textbf{do}
\item \hangindent=1.15em\hspace*{1.15em}Remove the dummy jobs from \(J_i\) and order the remaining jobs by Johnson's rule to obtain \(\pi_i\).
\item \textbf{return} \((\pi_1,\ldots,\pi_m)\).
\end{enumerate}
\hrule height .7pt
\end{minipage}
\par\medskip

In \hyperref[line:sort]{lines \ref*{line:sort}--\ref*{line:update}} of \paperref{Algorithm}{alg:grm}, GRM sorts the shops only once
per round, before making any assignments. It fixes all pairs for the
round before updating the loads. Ties in loads or processing times may
be broken arbitrarily.

The order in which a shop receives jobs can differ from the order in
which it processes them. Once the assignment is complete, both machines
in shop \(i\) follow the Johnson sequence \(\pi_i\), starting each
operation as early as possible.

\lead{Running time}
If \(n\leq m\), \paperref{line}{line:single} takes \(O(n)\) time and produces a schedule of
makespan \(P\), which is optimal. Otherwise, padding increases the number
of jobs to \(mq<2n\). Sorting and matching in each round take
\(O(m\log(m+1))\) time. Including the initial sort and the final sort
in each shop, the total running time is \(O(n\log n)\).

\lead{Load balancing}
For each shop \(i\) with \(J_i\ne\varnothing\), let
\[
 a_i^*=\max_{j\in J_i}a_j,\qquad b_i^*=\max_{j\in J_i}b_j.
\]

\begin{lemma}[\paperref{Proof in Appendix}{app:balance}]\label{lem:balance}
\resultmark{3}{Lemma \thelemma. Load balancing}
Under the GRM assignment, for every shop \(i\) with
\(J_i\ne\varnothing\) and every shop \(h\), we have
\begin{equation}\label{eq:balance}
 A_i-a_i^*\leq A_h,\qquad B_i-b_i^*\leq B_h.
\end{equation}
\end{lemma}

\emph{At either stage, subtract the duration of the longest operation
in shop \(i\). The remaining load is at most the load of any other
shop at that stage.} The two longest operations may belong to
different jobs.

Fix \(i\) and average~\eqref{eq:balance} over \(h=1,\ldots,m\) to obtain
\begin{equation}\label{eq:average}
 \begin{aligned}
 A_i-a_i^*&\leq\bar A\leq D\leq\OPT,\\
 B_i-b_i^*&\leq\bar B\leq D\leq\OPT.
 \end{aligned}
\end{equation}
We first use the average loads in~\eqref{eq:average} to prove a
\(2\)-approximation. We then return to the individual loads
in~\eqref{eq:balance} to sharpen the bound.

\subsection{From load balancing to a \texorpdfstring{\(2\)}{2}-approximation}\label{sec:approximation}

\paperref{Lemma}{lem:balance} bounds the load at each stage separately, yet
the makespan depends on both stages. How can we bound the makespan
using the load at just one stage?

Choose any shop \(i\) that finishes last and has at least one job.
Index its jobs by their positions \(1,\ldots,s\) in the Johnson sequence,
and let \(k\) be a critical job. By~\eqref{eq:line-time},
\[
 C_{\max}
 =\underbrace{a_1+\cdots+a_k}_{\text{first stage}}
  +\underbrace{b_k+\cdots+b_s}_{\text{second stage}}.
\]
Only job \(k\) contributes two terms to this sum. Every other job
contributes exactly one.

It is tempting to set aside both \(a_k\) and \(b_k\). Their sum is at most \(P\),
so it would suffice to bound the remaining terms by \(D\). The
difficulty is that~\eqref{eq:average} subtracts the longest operation
at a given stage, and that operation may belong to a job other than \(k\).

\emph{What if we set aside only the shorter operation of job \(k\)?}
Let \(x=\min\{a_k,b_k\}\), choosing \(a_k\) in case of a tie.
This leaves exactly one term \(y_j\) for each job \(j\), including \(k\).
We can therefore write
\begin{equation}\label{eq:split}
 C_{\max}=x+\sum_{j=1}^{s}y_j,\qquad
 y_j=\begin{cases}
 a_j,&j<k,\\
 \max\{a_k,b_k\},&j=k,\\
 b_j,&j>k.
 \end{cases}
\end{equation}

\begin{lemma}[\paperref{Proof in Appendix}{app:split}]\label{lem:split}
\resultmark{3}{Lemma \thelemma. Two bounds for a Johnson sequence}
For a Johnson sequence, the terms in~\eqref{eq:split} have the following properties.
\begin{enumerate}[label=\textup{(\arabic*)}]
\item\label{prop:stage} If \(a_k\leq b_k\), then \(y_j\leq b_j\) for all \(j\).
If \(a_k>b_k\), then \(y_j\leq a_j\) for all \(j\).
\item\label{prop:pair} For every \(j\), we have \(x+y_j\leq P\).
\end{enumerate}
\end{lemma}

\hyperref[prop:stage]{Property~(1)} lets us bound all the \(y_j\) by processing times at the
same stage. \hyperref[prop:pair]{Property~(2)} lets us pair \(x\) with \emph{any} term \(y_g\)
and bound their sum by \(P\). We are therefore free to choose \(g\)
to be the job with the longest operation at that stage. This is exactly
the choice we need to apply~\eqref{eq:average} to the remaining terms.

\begin{theorem}\label{thm:two}
\resultmark{3}{Theorem \thetheorem. A 2-approximation}
For any assignment satisfying~\eqref{eq:balance}, sequencing the jobs
in each shop by Johnson's rule and starting each operation as early as
possible gives a schedule with
\[
 C_{\max}\leq D+P\leq 2\,\OPT.
\]
\end{theorem}

\begin{proof}
\proofreturn{thm:two}
Suppose first that \(a_k\leq b_k\). Choose \(g\) in shop \(i\) with
\(b_g=b_i^*\). Although \(y_g\) may differ from \(b_g\), once we set
aside \(y_g\), bounding each remaining \(y_j\) by \(b_j\) gives precisely
\(B_i-b_g\) as an upper bound. By \paperref{Lemma}{lem:split}
and~\eqref{eq:average},
\[
 x+y_g\leq P,\qquad
 \sum_{j\ne g}y_j\leq\sum_{j\ne g}b_j=B_i-b_i^*\leq D.
\]
Substituting these bounds into~\eqref{eq:split} gives
\[
 C_{\max}=\underbrace{(x+y_g)\vphantom{\sum_{j\ne g}}}_{\leq P}
          +\underbrace{\sum_{j\ne g}y_j}_{\leq D}
 \leq P+D.
\]
If \(a_k>b_k\), choose \(g\) with \(a_g=a_i^*\). The same argument
gives \(C_{\max}\leq P+A_i-a_i^*\leq P+D\).
Finally, \(P+D\leq2\,\OPT\) by~\eqref{eq:lower-bounds}.
\end{proof}

\subsection{Improving the bound from \texorpdfstring{\(2\) to \(2-\tfrac{1}{2m}\)}{2 to 2 - 1/(2m)}}\label{sec:sharper}

The preceding proof bounds \(x+y_g\) by \(P\). The shorter operation
of the critical job takes at most half that time, since
\[
 x=\min\{a_k,b_k\}\leq\frac{a_k+b_k}{2}\leq\frac P2.
\]
We set aside \(y_g\) so that we could compare the remaining sum with
the loads of the other shops. \emph{When we use shop \(i\)'s own load,
we can keep \(y_g\) in the sum.} We then need to add only \(x\) to
that load.

\begin{theorem}[Makespan bound]\label{thm:guarantee}
\resultmark{3}{Theorem \thetheorem. Makespan bound}
Consider any assignment satisfying~\eqref{eq:balance}. In each shop,
sequence the jobs by Johnson's rule and start each operation as early
as possible. Let \(k\) be any critical job in a shop that finishes
last, and let \(x=\min\{a_k,b_k\}\). Then
\[
 C_{\max}\leq D+P-\frac{P-x}{m}
 \leq D+\left(1-\frac1{2m}\right)P.
\]
\end{theorem}

\begin{proof}
\proofreturn{thm:guarantee}
We use the notation of \paperref{Theorem}{thm:two}. Suppose first that
\(a_k\leq b_k\). For shop \(i\) itself, \paperref{Lemma}{lem:split} gives
\(y_j\leq b_j\) for all \(j\). Summing over all jobs in this shop gives
\[
 C_{\max}=x+\sum_{j=1}^{s}y_j
 \leq x+\sum_{j=1}^{s}b_j=x+B_i.
\]
For each \(h\ne i\), the proof of \paperref{Theorem}{thm:two} and
the load bound~\eqref{eq:balance} give
\[
 C_{\max}\leq P+B_i-b_i^*\leq P+B_h.
\]
Thus the additive term is \(P\) for each of the other \(m-1\) shops
and only \(x\) for shop \(i\). Adding the \(m\) inequalities gives
\begin{equation}\label{eq:retain-x}
 \begin{aligned}
 m C_{\max}
 &\leq\sum_{h=1}^m B_h+(m-1)P+x\\
 &\leq mD+(m-1)P+x.
 \end{aligned}
\end{equation}
Dividing by \(m\) and rearranging yields
\begin{equation}\label{eq:improvement}
 C_{\max}\leq D+P-\frac{P-x}{m}.
\end{equation}
Since \(x\leq P/2\), averaging saves at least \(P/(2m)\) over the
bound \(D+P\). This proves the second inequality.

If \(a_k>b_k\), we use the first-stage loads to obtain
\(C_{\max}\leq x+A_i\) and \(C_{\max}\leq P+A_h\) for \(h\ne i\).
Averaging these \(m\) inequalities gives the same bound.
\end{proof}

GRM satisfies~\eqref{eq:balance}. The two lower bounds
in~\eqref{eq:lower-bounds} and the running time analysis in
\paperref{Section}{sec:matching} now give the following corollary.

\begin{corollary}\label{cor:ratio}
\resultmark{3}{Corollary \thecorollary. Approximation guarantee}
GRM is a \((2-\tfrac{1}{2m})\)-approximation algorithm with running time
\(O(n\log n)\).
\end{corollary}

\section{Tight worst-case analysis of GRM}\label{sec:tight}

For a single shop, Johnson's rule gives an optimal schedule, so \(R_1=1\).
We consider \(m\geq 3\) and \(m=2\) separately. Both families of instances
below have positive integer processing times, and both lower bounds hold
regardless of how ties are broken.

\subsection{Three or more shops}\label{sec:many}

\begin{theorem}\label{thm:many}
\resultmark{3}{Theorem \thetheorem. Three or more shops}
For every \(m\geq 3\), the worst-case approximation ratio of GRM is
\(R_m=2-\tfrac{1}{2m}\).
\end{theorem}

\begin{proof}
\proofreturn{thm:many}
By \paperref{Corollary}{cor:ratio}, it suffices to prove the lower bound.
The idea is to force GRM to assign two identical jobs \(G=(N,N)\) to
the same shop. In an optimal schedule, we can assign them to different
shops and have all shops finish at exactly the same time.

\emph{Construction.}
We want one copy of \(G\) to come last in the first group and the other
to come first in the second group when the jobs are sorted by first-stage
processing time. The key is to make the second-stage processing time of
\(G\) the \emph{longest} in the first group and the \emph{shortest} in
the second. To this end, we place \(m-1\) jobs of type \(V\) before the
two copies of \(G\) and \(m-1\) jobs of type \(U\) after them. We add
unit jobs \(S\) to equalize the first-stage loads in the optimal schedule.
For a positive integer \(t\), let \(N=mt+3\).
\paperref{Table}{tab:many-jobs} lists the jobs in nonincreasing order of
first-stage processing time.

\begin{table}[!htb]
\centering
\small
\caption{A family of instances for \(m\geq 3\), with \(N=mt+3\).}\label{tab:many-jobs}
\begin{tabular*}{.88\linewidth}{@{\extracolsep{\fill}}cccc@{}}
\toprule
Job type & First-stage time & Second-stage time & Number of jobs\\
\midrule
\(V\) & \(N+1\) & \(1\) & \(m-1\)\\
\(G\) & \(N\) & \(N\) & \(2\)\\
\(U\) & \(2\) & \(N+1\) & \(m-1\)\\
\(S\) & \(1\) & \(1\) & \((m-1)N+3\)\\
\bottomrule
\end{tabular*}
\end{table}

\emph{The GRM schedule.}
Let \(i\) be the shop that receives \(G\) in the first round.
Its second-stage load is now \(N\), and all other shops have load \(1\)
at this stage. In the second group, the second-stage processing
time of \(G\) is \(N\), one unit less than that of each \(U\).
Reverse matching pairs the most heavily loaded shop with the job having
the shortest second-stage processing time. Thus shop \(i\) receives the
second copy of \(G\) as well.

We chose \(N=mt+3\) to make the number of unit jobs divisible by \(m\).
Since \((m-1)N+3=m(N-t)\), each shop receives \(N-t\) unit jobs.
Write \(S^r\) for a sequence of \(r\) unit jobs. In every shop other
than \(i\), Johnson's rule gives the sequence \(S^{N-t},U,V\), with
completion time \((N-t)+(N+4)\).

In shop \(i\), each job has the same processing time at both stages.
In~\eqref{eq:line-time}, only the job at the cut contributes twice.
Choosing either copy of \(G\) as the critical job maximizes the sum.
The two copies together contribute \(3N>N+4\) in total.
Shop \(i\) finishes last, and
\begin{equation}\label{eq:many-alg}
 C_{\max}=T_i
 =\underbrace{2N}_{\text{critical }G}
 +\underbrace{N}_{\text{other }G}
 +\underbrace{(N-t)}_{\text{unit jobs}}
 =\left(4-\frac1m\right)N+\frac3m .
\end{equation}

\emph{An optimal schedule.}
Assign the two copies of \(G\) to different shops, each with sequence
\(U,G,V\). This sequence has first-stage load \(2N+3\).
Replacing \(G\) by \(N\) unit jobs leaves this load unchanged, giving
the sequence for another \(m-3\) shops. To obtain the same load in the
last shop, assign it \(2N+3\) unit jobs. The schedule in
\paperref{Table}{tab:many-opt} uses exactly the available number of unit jobs,
since
\[
 (m-3)N+(2N+3)=(m-1)N+3.
\]

\begin{table}[!htb]
\centering
\small
\caption{An optimal schedule for the instance in \paperref{Table}{tab:many-jobs}.}\label{tab:many-opt}
\begin{tabular*}{.8\linewidth}{@{\extracolsep{\fill}}ccc@{}}
\toprule
Number of shops & Job sequence & Completion time\\
\midrule
\(2\) & \(U,G,V\) & \(2N+4\)\\
\(m-3\) & \(U,S^N,V\) & \(2N+4\)\\
\(1\) & \(S^{2N+3}\) & \(2N+4\)\\
\bottomrule
\end{tabular*}
\end{table}

\FloatBarrier
Consider the sequence \(U,G,V\). The first machine completes \(G\)
at time \(N+2\), one time unit before the second machine completes \(U\).
At time \(2N+3\), the first machine completes \(V\) just as the second
machine completes \(G\). One more time unit on the second machine
completes \(V\).

For \(U,S^N,V\), each machine processes the \(N\) unit jobs in the same
order during the interval previously occupied by \(G\) on that machine.
In the last shop, the first unit job finishes at time \(2\), and one job
finishes every time unit thereafter. Thus \emph{all shops finish at time
\(2N+4\)}, giving \(\OPT\leq 2N+4\).

To prove optimality, it suffices to consider the total first-stage load.
We have
\[
\begin{aligned}
 \sum_{j\in J}a_j
 &=(m-1)(N+1)+2N+2(m-1)+(m-1)N+3\\
 &=m(2N+3).
\end{aligned}
\]
Hence \(\bar A=2N+3\). Every assignment gives some shop a first-stage
load of at least \(\bar A\). Once the last job in that shop
completes its first operation, it still needs at least one time unit on
the second machine, since \(b_j\geq 1\) for every job \(j\).
Thus \(\OPT\geq\bar A+1=2N+4\). Together with the feasible schedule
above, this gives
\begin{equation}\label{eq:many-opt}
 \OPT=2N+4 .
\end{equation}

\emph{The ratio.}
Combining~\eqref{eq:many-alg} and~\eqref{eq:many-opt} and letting
\(t\) tend to infinity with \(N=mt+3\), we obtain
\[
 \frac{C_{\max}}{\OPT}
 =\frac{\left(4-\frac1m\right)N+\frac3m}{2N+4}
 \longrightarrow\frac{4-1/m}{2}=2-\frac1{2m}.
\]
Consequently, \(R_m\geq 2-\tfrac{1}{2m}\), matching the upper bound in
\paperref{Theorem}{thm:guarantee}.
\end{proof}

\paragraph{Why a limit is necessary.}\label{par:limit}
Suppose all processing times are positive. In each shop that receives
at least one job, the second machine must wait for the first job to
complete its first operation. After the first machine finishes its last
job, the second machine still has to process that job. In an optimal
schedule, the load at each stage of every shop is therefore strictly less
than \(\OPT\). Taking averages gives \(D<\OPT\). By
\paperref{Theorem}{thm:guarantee} and \(P\leq\OPT\),
\[
 C_{\max}\leq D+\left(1-\frac1{2m}\right)P
 <\left(2-\frac1{2m}\right)\OPT .
\]
If zero processing times are allowed, \(D\) may equal \(\OPT\).
\paperref{Appendix}{app:strict} shows that the strict bound still holds for
GRM whenever \(\OPT>0\). Thus, for \(m\geq 3\), the ratio can be
arbitrarily close to \(2-\tfrac{1}{2m}\), but no finite instance attains this
supremum.

\subsection{Two shops}\label{sec:two}

For \(m=2\), \paperref{Corollary}{cor:ratio} gives an upper bound of \(7/4\).
In each round, one job goes to each shop. Retaining the dummy job, if
any, gives a one-to-one pairing of the jobs in the two shops. We use
this pairing to sharpen the bound to \(5/3\).

Let \(k\) be a critical job in a shop that finishes last, and let
\(x=\min\{a_k,b_k\}\). By \paperref{Theorem}{thm:guarantee},
\[
 C_{\max}\leq D+\frac P2+\frac x2
 \leq \frac32\,\OPT+\frac x2 .
\]
If \(x\leq\OPT/3\), then \(x/2\leq\OPT/6\), so
\(C_{\max}\leq(3/2+1/6)\OPT=5\OPT/3\).
This suggests classifying jobs according to their shorter processing
time. We call job \(j\) \emph{large} if \(\min\{a_j,b_j\}>\OPT/3\)
and \emph{small} otherwise.

\emph{In an optimal schedule, each shop processes at most one large job.}
Indeed, if a shop processed two large jobs \(u\) and \(v\), in that order,
its completion time would exceed the optimum, since
\[
 a_u+a_v+b_v>\frac{\OPT}{3}+\frac{\OPT}{3}+\frac{\OPT}{3}=\OPT.
\]

The bound above settles the case in which \(k\) is small. If \(k\) is
large, every other job assigned to its shop in an optimal schedule must
be small. We compare the sets of jobs that share a shop with \(k\)
in the two schedules. Pairing jobs by round then yields the same bound
when \(k\) is large.

\begin{lemma}[\paperref{Proof in Appendix}{app:two}]\label{lem:two}
\resultmark{3}{Lemma \thelemma. Upper bound for two shops}
For \(m=2\), the makespan of the GRM schedule satisfies
\[
 C_{\max}\leq\frac53\,\OPT .
\]
\end{lemma}

\Needspace{11\baselineskip}
\begin{theorem}\label{thm:two-tight}
\resultmark{3}{Theorem \thetheorem. Exact ratio for two shops}
The worst-case approximation ratio of GRM for two shops is \(R_2=5/3\).
\end{theorem}

\begin{proof}
\proofreturn{thm:two-tight}
In view of \paperref{Lemma}{lem:two}, it suffices to construct a family of
instances on which the ratio of the GRM makespan to the optimum tends
to \(5/3\).

\emph{Construction.}
For an integer \(N\geq2\), let \(T=1+2+\cdots+N=N(N+1)/2\).
\paperref{Table}{tab:two-jobs} specifies the \(4N+2\) jobs in the instance.

\begin{table}[!htb]
\centering
\small
\caption{A family of two-shop instances, with \(r=1,\ldots,N\).}\label{tab:two-jobs}
\begin{tabular*}{.88\linewidth}{@{\extracolsep{\fill}}cccc@{}}
\toprule
Job type & First-stage time & Second-stage time & Number of jobs\\
\midrule
\(G\) & \(2T\) & \(T\) & \(1\)\\
\(L\) & \(N+1\) & \(2T\) & \(1\)\\
\(X_r\) & \(r\) & \(r\) & \(3\) for each \(r\)\\
\(Z_r\) & \(r\) & \(1\) & \(1\) for each \(r\)\\
\bottomrule
\end{tabular*}
\end{table}

\FloatBarrier
A useful feature of this construction is that \emph{every job is small}.
Job \(G\) alone requires \(3T\) time units, so \(\OPT\geq3T\).
Since \(N+1\leq T\) for \(N\geq 2\), the shorter processing time of
each job is at most \(T\leq\OPT/3\).

The key is to keep the second-stage load strictly lower in the shop
that receives \(G\) than in the other shop. Whenever the two jobs in a group
have different second-stage processing times, reverse matching will then
assign the job with the longer second operation to the shop with \(G\).

\emph{The GRM schedule.}
Since \(2T>N+1>N\), the first group consists of \(G\) and \(L\).
Label the shop that receives \(G\) as shop~1 and the other as shop~2.
After the first round, the second-stage loads satisfy
\[
 B_1=T,\qquad B_2=2T,\qquad B_2-B_1=T .
\]
For each \(r=N,N-1,\ldots,1\), the three copies of \(X_r\) and the
single \(Z_r\) all have first-stage processing time \(r\) and form two
groups. Regardless of how ties are broken, these groups are
\[
 (X_r,X_r)\qquad\text{and}\qquad(X_r,Z_r)
\]
in some order. Assigning the first kind of pair leaves \(B_2-B_1\)
unchanged. Assigning the second increases one load by \(r\) and the
other by \(1\), reducing the gap by at most \(r-1\).

Can shop~1 ever catch up with shop~2? Over all the remaining rounds,
\(B_2-B_1\) can decrease by at most
\[
 \sum_{r=1}^{N}(r-1)=T-N<T .
\]
The initial gap is \(T\), so \(B_2-B_1\geq N>0\) at the start of every
subsequent round. Thus shop~1 receives \(X_r\) from each pair
\((X_r,Z_r)\). When \(r=1\), the jobs are identical, and we may label
the one assigned to shop~1 as \(X_1\). \paperref{Table}{tab:two-grm}
summarizes the assignment.

\begin{table}[!htb]
\centering
\small
\caption{The GRM assignment for the instance in \paperref{Table}{tab:two-jobs}.}\label{tab:two-grm}
\begin{tabular*}{.8\linewidth}{@{\extracolsep{\fill}}ccc@{}}
\toprule
Shop & First round & Two rounds for each \(r\)\\
\midrule
\(1\) & \(G\) & \(X_r,X_r\)\\
\(2\) & \(L\) & \(X_r,Z_r\)\\
\bottomrule
\end{tabular*}
\end{table}

\FloatBarrier
Evaluate~\eqref{eq:line-time} at the position of \(G\) in shop~1.
Each \(X_r\) contributes \(r\) whether it precedes or follows \(G\),
since its two processing times are equal. Hence
\begin{equation}\label{eq:two-alg}
 C_{\max}\geq
 \underbrace{2T+T\vphantom{\sum_{r=1}^N}}_{\text{job }G}
 +\underbrace{2\sum_{r=1}^{N}r}_{\text{remaining jobs}}=5T .
\end{equation}

\Needspace{13\baselineskip}
\emph{An upper bound on the optimum.}
Now assign \(L\) and \(G\) to the same shop, with \(L\) immediately
before \(G\). The second operation of \(L\) and the first operation
of \(G\) can start and finish together, as both take \(2T\) time units.
While the second machine then processes \(G\), the first machine has
exactly the \(T\) time units it needs to process all the \(Z_r\) jobs.

Accordingly, let shop~1 process \(L,G,Z_N,\ldots,Z_1\) and let shop~2
process all copies of the \(X_r\) jobs. \paperref{Table}{tab:two-schedule}
shows how the two machines in shop~1 operate.

\begin{table}[!htb]
\centering
\small
\caption{Processing intervals in shop~1 in the comparison schedule.}\label{tab:two-schedule}
\begin{tabular*}{.8\linewidth}{@{\extracolsep{\fill}}ccc@{}}
\toprule
First machine & Second machine & Duration\\
\midrule
\(L\) & Idle & \(N+1\)\\
\(G\) & \(L\) & \(2T\)\\
\(Z_N,\ldots,Z_1\) & \(G\) & \(T\)\\
Idle & \(Z_N,\ldots,Z_1\) & \(N\)\\
\bottomrule
\end{tabular*}
\end{table}

Adding the lengths of the four intervals gives
\[
 T_1=(N+1)+2T+T+N=3T+2N+1.
\]
In shop~2, each job has equal processing times at the two stages.
As in \paperref{Section}{sec:many}, its completion time is
\[
 T_2=\sum_{j\in J_2}a_j+\max_{j\in J_2}a_j
 =3\sum_{r=1}^{N}r+N=3T+N .
\]
This schedule is feasible, so
\begin{equation}\label{eq:two-opt}
 \OPT\leq\max\{T_1,T_2\}=3T+2N+1 .
\end{equation}

\Needspace{22\baselineskip}
\emph{A lower bound on the ratio.}
By~\eqref{eq:two-alg} and~\eqref{eq:two-opt},
\[
 \frac{C_{\max}}{\OPT}
 \geq\frac{5T}{3T+2N+1}
 =\frac{5}{3+(2N+1)/T}.
\]
Since \(T=N(N+1)/2\), the term \((2N+1)/T\) tends to zero as \(N\)
tends to infinity. Thus
\[
 R_2\geq\lim_{N\to\infty}\frac{5T}{3T+2N+1}=\frac53 .
\]
\paperref{Lemma}{lem:two} now gives \(R_2=5/3\).
\end{proof}

Instances consisting entirely of small jobs therefore suffice to bring
the ratio arbitrarily close to \(5/3\). The analysis in
\paperref{Appendix}{app:two} shows that large jobs cannot make the ratio
any worse.

\phantomsection\label{proof:main}Together with \(R_1=1\) and the running time analysis in
\paperref{Section}{sec:matching}, \paperref{Theorems}{thm:many} and~\ref{thm:two-tight}
complete the proof of \paperref{Theorem}{thm:main}.

For every fixed \(m\), the approximation ratio of GRM is strictly below
\(2\), but the gap tends to zero as \(m\) grows. Can we modify the
grouping or matching rule to obtain a \((2-\delta)\)-approximation in
\(O(n\log n)\) time for some constant \(\delta>0\) independent of \(m\)?

\FloatBarrier

\Needspace{15\baselineskip}
\phantomsection
\pdfbookmark[1]{References}{grmrefs}
\begingroup
\small
\setlength{\bibsep}{.55em}

\endgroup

\clearpage
\appendix
\numberwithin{equation}{section}
\numberwithin{table}{section}

\section{A property of Johnson's rule}\label{app:johnson-pair}

\begin{proof}[Proof of \paperref{Lemma}{lem:johnson-pair}]
\proofreturn{lem:johnson-pair}
If \(u=v\), then \(a_u+b_v=a_u+b_u\leq P\) by definition.
Suppose that \(u\) precedes \(v\).

If both jobs belong to the first block, they appear in nondecreasing
order of first-stage processing time. Thus \(a_u\leq a_v\), and
\[
 a_u+b_v\leq a_v+b_v\leq P.
\]
If both jobs belong to the second block, they appear in nonincreasing
order of second-stage processing time. Thus \(b_v\leq b_u\), and
\[
 a_u+b_v\leq a_u+b_u\leq P.
\]
Otherwise, \(u\) belongs to the first block and \(v\) to the second.
Since \(a_u\leq b_u\) and \(b_v<a_v\), we have
\[
 2a_u\leq a_u+b_u\leq P,\qquad 2b_v<a_v+b_v\leq P.
\]
Each of \(a_u\) and \(b_v\) is therefore at most \(P/2\), so their sum
is at most \(P\).
\end{proof}

\Needspace{11\baselineskip}
\section{The completion time of a shop}\label{app:line-time}

\begin{proof}[Proof of \paperref{Lemma}{lem:line-time}]
\proofreturn{lem:line-time}
Fix any job \(j\) and consider the instant at which the second machine
starts processing it. By then, the first machine must have completed
jobs \(1,\ldots,j\). From that instant onward, the second machine
must process jobs \(j,\ldots,s\). These two sets of operations occupy
disjoint time intervals, so
\[
 T_i\geq
 \underbrace{\sum_{r=1}^{j}a_r}_{\text{first machine}}
 +\underbrace{\sum_{r=j}^{s}b_r}_{\text{second machine}}
 =F_j.
\]
Since this holds for every \(j\), we obtain
\[
 T_i\geq \max_{1\leq j\leq s}F_j.
\]

To see when equality holds, let \(t\) be the \emph{first job processed
by the second machine after its last idle period}. If the second machine
works continuously from the start of its first job until it finishes
its last, take \(t=1\).

If \(t>1\), the second machine was idle because it was waiting for the
first machine to finish job \(t\). If \(t=1\), the second machine was
available from time zero. In either case, \emph{job \(t\) starts on
the second machine as soon as it finishes on the first}.

The first machine works continuously from time zero until it finishes
job \(t\), at time \(a_1+\cdots+a_t\). The second machine then works
without interruption for \(b_t+\cdots+b_s\) time units. Hence
\[
 T_i=
 \underbrace{\sum_{r=1}^{t}a_r}_{\text{jobs }1,\ldots,t\text{ on machine 1}}
 +\underbrace{\sum_{r=t}^{s}b_r}_{\text{jobs }t,\ldots,s\text{ on machine 2}}
 =F_t.
\]
Thus \(T_i\) is at least every \(F_j\) and equals one of them. It follows that
\[
 T_i=\max_{1\leq j\leq s}F_j.\qedhere
\]
\end{proof}

\section[Proof of the load balancing lemma]{Proof of the \hyperref[lem:balance]{load balancing lemma}}\label{app:balance}

\emph{Grouping alone controls the differences in first-stage loads.}
All that matters at the first stage is that each shop receives one job
from each group. This leaves us free to choose the assignment within
each group solely to balance the second-stage loads.

Fix shops \(i\) and \(h\) with \(J_i\ne\varnothing\). If \(n\leq m\),
each shop receives at most one job, so both left-hand sides
of~\eqref{eq:balance} are zero. Suppose henceforth that \(n>m\).
There are \(q=\lceil n/m\rceil\) groups. We retain any dummy jobs
in the last group since they contribute nothing to either load.

If job \(j\) is assigned to shop \(i\) in round \(r\), write
\(a_{i,r}=a_j\) and \(b_{i,r}=b_j\). A single index identifies a job,
whereas the two indices identify a shop and a round, respectively.

\subsection{The first-stage load bound}

GRM forms the groups in nonincreasing order of first-stage processing
time. The job that shop \(i\) receives in the first round therefore
has the largest first-stage processing time among its jobs, so
\(a_i^*=a_{i,1}\).

After subtracting \(a_{i,1}\) from \(A_i\), we compare the two shops
\emph{one round apart}. Pair the job that shop \(i\) receives in round
\(r+1\) with the job that shop \(h\) receives in round \(r\). Even the
longest first-stage operation in the later group takes no longer than
the shortest one in the earlier group. Thus
\(a_{i,r+1}\leq a_{h,r}\) for \(1\leq r<q\), and
\[
 \begin{aligned}
 A_i-a_i^*&=a_{i,2}+a_{i,3}+\cdots+a_{i,q}\\
 &\leq a_{h,1}+a_{h,2}+\cdots+a_{h,q-1}\leq A_h.
 \end{aligned}
\]

\subsection{The second-stage load bound}

We now consider only the second-stage loads. Let \(\Delta_r\) be the
load of shop \(i\) minus that of shop \(h\) after round \(r\). This
difference can be negative. Initially \(\Delta_0=0\), and in each round
\begin{equation}\label{eq:delta}
 \Delta_r=\sum_{t=1}^r b_{i,t}-\sum_{t=1}^r b_{h,t}
 =\Delta_{r-1}+b_{i,r}-b_{h,r}.
\end{equation}
If shop \(i\) starts the round with a strictly greater load, reverse
matching gives \(b_{i,r}\leq b_{h,r}\), so the difference cannot
increase. Otherwise, even if shop \(i\) ends the round with a greater
load, the excess cannot exceed its own increment \(b_{i,r}\).
By~\eqref{eq:delta},
\[
 \begin{aligned}
 \Delta_{r-1}>0\quad &\Longrightarrow\quad
 \Delta_r=\Delta_{r-1}+\underbrace{b_{i,r}-b_{h,r}}_{\leq 0}\leq\Delta_{r-1},\\
 \Delta_{r-1}\leq 0\quad &\Longrightarrow\quad
 \Delta_r=\underbrace{\Delta_{r-1}}_{\leq 0}+b_{i,r}-\underbrace{b_{h,r}}_{\geq 0}
 \leq b_{i,r}.
 \end{aligned}
\]
Combining the two cases gives
\begin{equation}\label{eq:recursive}
 \Delta_r\leq\max\{\Delta_{r-1},b_{i,r}\}.
\end{equation}
Applying~\eqref{eq:recursive} repeatedly, starting with round \(q\), yields
\[
 B_i-B_h=\Delta_q\leq\max\{\Delta_0,b_{i,1},\ldots,b_{i,q}\}=b_i^*.
\]
Thus \(B_i-b_i^*\leq B_h\). Together with the first-stage bound, this
proves \paperref{Lemma}{lem:balance}.\hfill\hyperref[lem:balance]{\(\square\)}

\section[Proof of Lemma~\ref*{lem:split}]{Proof of \paperref{Lemma}{lem:split}}\label{app:split}

We use the notation of \paperref{Section}{sec:approximation}. Let \(k\) be a
critical job in shop \(i\). Setting aside \(x=\min\{a_k,b_k\}\) in the
expression for the makespan leaves one term \(y_j\) for each job \(j\).
We first show that the processing times at a single stage suffice to
bound all these terms. We then show that any one of them can be paired
with \(x\) to give a sum of at most \(P\).

\subsection{Bounding all terms by processing times at a single stage}

Suppose first that \(a_k\leq b_k\). Setting aside \(a_k\) leaves
\[
 a_1,\ldots,a_{k-1},b_k,\ldots,b_s.
\]
From job \(k\) onward, all terms are already second-stage processing
times. It remains to consider the jobs preceding \(k\). Since \(k\)
belongs to the first block under Johnson's rule, every job preceding
it also belongs to that block and satisfies \(a_j\leq b_j\). Hence
\[
 \begin{aligned}
 y_j&=a_j\leq b_j &&(j<k),\\
 y_j&=b_j &&(j\geq k).
 \end{aligned}
\]
Thus \(y_j\leq b_j\) for every \(j\). Summing gives
\[
 \begin{aligned}
 C_{\max}-x&=a_1+\cdots+a_{k-1}+b_k+\cdots+b_s\\
 &\leq b_1+\cdots+b_s=B_i.
 \end{aligned}
\]

Now suppose that \(a_k>b_k\). Setting aside \(b_k\) leaves
\[
 a_1,\ldots,a_k,b_{k+1},\ldots,b_s.
\]
Job \(k\) belongs to the second block under Johnson's rule, so every
job following it satisfies \(b_j<a_j\). Thus \(y_j\leq a_j\) for
every \(j\), and
\[
 \begin{aligned}
 C_{\max}-x&=a_1+\cdots+a_k+b_{k+1}+\cdots+b_s\\
 &\leq a_1+\cdots+a_s=A_i.
 \end{aligned}
\]

\subsection{Pairing any remaining term with the shorter processing time}

By \paperref{Lemma}{lem:johnson-pair}, \(a_u+b_v\leq P\) whenever \(u\leq v\)
in the sequence given by Johnson's rule. Since \(x=\min\{a_k,b_k\}\),
we have both \(x\leq a_k\) and \(x\leq b_k\). Depending on the position
of \(j\) relative to \(k\), we obtain
\[
 \begin{aligned}
 j<k\quad &\Longrightarrow\quad x+y_j=x+a_j\leq a_j+b_k\leq P,\\
 j=k\quad &\Longrightarrow\quad x+y_j=a_k+b_k\leq P,\\
 j>k\quad &\Longrightarrow\quad x+y_j=x+b_j\leq a_k+b_j\leq P.
 \end{aligned}
\]
Thus \(x+y_j\leq P\) in all three cases, proving
\paperref{Lemma}{lem:split}.\hfill\hyperref[lem:split]{\(\square\)}
\Needspace{11\baselineskip}
\section{The upper bound for two shops}\label{app:two}

\paperref{Section}{sec:two} establishes the \(5/3\) bound when the critical job is
small. It remains to prove \paperref{Lemma}{lem:two} when the critical job is
large. GRM is optimal if \(\OPT=0\) or \(n\leq2\), so assume that
\(\OPT>0\) and \(n>2\).

Rescale all processing times so that \(\OPT=3\). Let \(k\) be a critical
job in a shop that finishes last in the GRM schedule. Since \(k\) is
large, \(a_k>1\) and \(b_k>1\). Our goal is to show that \(C_{\max}\leq5\).
Suppose, to the contrary, that \(C_{\max}>5\).

\paragraph{Proof outline.}
Which jobs share a shop with \(k\) in each schedule? Fix an optimal
schedule and let \(X\) consist of the jobs that GRM assigns to the same
shop as \(k\) but that the optimal schedule assigns to the other shop.
Let \(H\) consist of all jobs that GRM assigns to the shop without \(k\). For a set \(S\) of jobs, let \(c(S)\) be the sum, over all
jobs in \(S\), of their shorter processing times. The proof has three steps.
\begin{enumerate}
\item We show that a makespan greater than \(5\) forces \hyperref[step:drive]{\(c(X)>2\)}.
\item Since both shops in the optimal schedule finish by time \(3\), we
can bound the work assigned to the other shop by GRM and obtain \hyperref[step:other]{\(c(H)<1\)}.
\item We use the pairing of jobs in each round to prove \hyperref[step:pairs]{\(c(X)<2\)},
contradicting the \hyperref[eq:xlarge]{first step}.
\end{enumerate}

To keep the pairs intact, we retain the dummy job, if any. We place it
first in its assigned shop in the GRM schedule and last in either shop
in the optimal schedule. Neither makespan changes.

\subsection{Which jobs drive the makespan above 5?}\label{step:drive}

\paperref{Table}{tab:two-sets} gives the notation for the four sets of jobs
in the two schedules.

\begin{table}[!htb]
\centering
\small
\caption{Job sets in the GRM schedule and the fixed optimal schedule.}
\label{tab:two-sets}
\begin{tabular*}{.8\linewidth}{@{\extracolsep{\fill}}lcc@{}}
\toprule
Schedule & Shop processing \(k\) & Other shop\\
\midrule
GRM & \(I\) & \(H\)\\
Optimal & \(U\) & \(W\)\\
\bottomrule
\end{tabular*}
\end{table}

By definition, \(k\in I\cap U\) and \(X=I\cap W\). Thus \(I\) is the
disjoint union of \(I\cap U\), the jobs that share a shop with \(k\) in
both schedules, and \(X\).

Write \(c_j=\min\{a_j,b_j\}\) and \(\ell_j=\max\{a_j,b_j\}\). For any
set \(S\) of jobs, write \(c(S)=\sum_{j\in S}c_j\) and
\(B(S)=\sum_{j\in S}b_j\). In the optimal schedule, choose either
\(S=U\) or \(S=W\) and any job \(j\in S\). In the sum in
\eqref{eq:line-time} corresponding to the position of \(j\), job \(j\)
contributes both processing times, \(c_j+\ell_j\), and every other job
\(t\) contributes at least \(c_t\). Since the shop finishes by time \(3\),
\begin{equation}\label{eq:optcut}
 c(S)+\ell_j\leq3,\qquad S\in\{U,W\},\quad j\in S .
\end{equation}

Now consider the sum in \eqref{eq:line-time} that gives the GRM makespan
at the critical job \(k\). \emph{Every job \(j\in I\) with \(c_j\leq1\)
contributes exactly \(c_j\) to this sum.} Indeed, if \(j\) is in the
first block of the Johnson sequence, then
\(a_j\leq1<a_k\), so \(j\) precedes \(k\) and contributes \(a_j\).
If \(j\) is in the second block, then \(b_j\leq1<b_k\), so \(j\) follows
\(k\) and contributes \(b_j\).

Taking \(S=U\) and \(j=k\) in \eqref{eq:optcut} gives
\(c(U\setminus\{k\})\leq3-a_k-b_k<1\). Thus each job \(j\in I\cap U\)
other than \(k\) contributes only \(c_j\). Including both operations of
\(k\), the total contribution of \(I\cap U\) is
\[
 c(I\cap U)+\ell_k\leq c(U)+\ell_k\leq3 .
\]
\emph{Since the makespan exceeds \(5\), the jobs in \(X\) must
contribute more than \(2\).}

It remains to identify which processing time each job in \(X\)
contributes. Suppose that some \(g\in W\) satisfies \(c_g>1\).
By \eqref{eq:optcut}, \(c(W\setminus\{g\})\leq3-a_g-b_g<1\).
Each job \(j\in X\setminus\{g\}\) therefore contributes \(c_j\).
If \(g\in X\), its contribution is at most \(\ell_g\).
Thus, whether or not \(g\in X\), the total contribution of \(X\) is at
most
\[
 \ell_g+c(W)-c_g\leq3-c_g<2 ,
\]
a contradiction. Hence \(c_j\leq1\) for every \(j\in W\).
In particular, each job \(j\in X\) contributes exactly \(c_j\), so
\begin{equation}\label{eq:xlarge}
 C_{\max}=c(I)+\ell_k,\qquad \boxed{c(X)>2}.
\end{equation}

\subsection{What bound does the optimal schedule give for the other shop?}\label{step:other}

To obtain \(I\) from \(U\), remove the jobs that GRM assigns to \(H\)
and add the jobs in \(X\). Thus
\[
 c(I)=c(U)-c(H\cap U)+c(X).
\]
By \eqref{eq:xlarge} and \(c(U)+\ell_k\leq3\),
\[
 \begin{aligned}
 5<C_{\max}&=c(U)+\ell_k-c(H\cap U)+c(X)\\
            &\leq3-c(H\cap U)+c(X).
 \end{aligned}
\]
Consequently, \(c(H\cap U)<c(X)-2\). In the other shop in the optimal
schedule, \(B(W)\leq3\), so
\[
 B(H\cap W)=B(W)-B(X)\leq3-c(X).
\]
Adding the two bounds cancels \(c(X)\). Since \(c_j\leq b_j\), we obtain
\begin{equation}\label{eq:smallM}
 c(H)\leq\underbrace{c(H\cap U)+B(H\cap W)}_{M}
 <\bigl(c(X)-2\bigr)+\bigl(3-c(X)\bigr)=1 .
\end{equation}
We denote the sum under the brace by \(M\). Keeping the full
second-stage processing times of the jobs in \(H\cap W\) will allow us
to compare second-stage loads directly.

\Needspace{18\baselineskip}
\subsection{How does pairing lead to a contradiction?}\label{step:pairs}

We have shown that \(c(X)>2\) and \(c(H)<1\). Each round assigns
one job to each shop. We can therefore pair each job in \(X\) with the
job in \(H\) assigned in the same round. These pairs will give us the
contradictory bound \(c(X)<2\).

By \eqref{eq:optcut} and \(c(W)\geq c(X)>2\), every \(j\in X\)
satisfies
\[
 a_j\leq\ell_j\leq3-c(W)<1<a_k .
\]
GRM forms groups in nonincreasing order of first-stage processing time.
Jobs \(k\) and \(j\) both belong to \(I\), so they cannot be assigned
in the same round. It follows that GRM assigns \(k\) before every
job in \(X\).

List the pairs in order of assignment as
\[
 (i_1,h_1),\ (i_2,h_2),\ \ldots,\ (i_s,h_s),\qquad i_r\in X,\quad h_r\in H .
\]
Here \(r\) indexes the pairs. The corresponding rounds need not be
consecutive. We distinguish two cases according to the second-stage
processing times within each pair.

\paragraph{Case 1. Every pair satisfies \(b_{i_r}\leq b_{h_r}\).}
To compare \(c_{i_r}\) and \(c_{h_r}\), consider which operation of
\(h_r\) is shorter. Set \(a_{i_{s+1}}=0\) to cover the last pair.

If \(c_{h_r}=b_{h_r}\), then
\(c_{i_r}\leq b_{i_r}\leq b_{h_r}=c_{h_r}\).
If \(c_{h_r}=a_{h_r}\), then \(c_{i_r}\) may exceed \(c_{h_r}\).
In this case, \emph{compare \(h_r\) with \(i_{r+1}\) in the next pair}.
The order of the groups gives \(a_{h_r}\geq a_{i_{r+1}}\), so
\[
 c_{i_r}-c_{h_r}\leq a_{i_r}-a_{h_r}\leq a_{i_r}-a_{i_{r+1}} .
\]
Since \(a_{i_r}-a_{i_{r+1}}\geq0\), in either case we have
\[
 c_{i_r}-c_{h_r}\leq a_{i_r}-a_{i_{r+1}} .
\]
Summing over the pairs makes the right-hand side telescope. The jobs
\(h_r\) are distinct, so \eqref{eq:smallM} and \(a_{i_1}<1\) yield
\[
 c(X)\leq\sum_{r=1}^{s}c_{h_r}+a_{i_1}\leq c(H)+a_{i_1}<1+1=2 .
\]

\Needspace{27\baselineskip}
\paragraph{Case 2. Some pair satisfies \(b_{i_r}>b_{h_r}\).}
Let \((i,h)\) be the \emph{last} such pair. Every subsequent pair then
satisfies \(b_{i_r}\leq b_{h_r}\).
Consider the round in which GRM assigns \(i\) and \(h\).
Let \(I^-\) and \(H^-\) be the jobs in \(I\) and \(H\), respectively,
assigned before this round. Let \(H^+\) be the jobs in \(H\) assigned
after it.

Since \(b_i>b_h\), the reverse matching rule implies that
\(B(I^-)\leq B(H^-)\) at the start of the round. As \(k\in I^-\),
\[
 B(H^-)\geq B(I^-)\geq b_k>1>M .
\]
Hence some job \(g\in H^-\cap U\) must satisfy \(b_g>a_g\).
Otherwise, \(c_j=b_j\) for all \(j\in H^-\cap U\), and \(M\) already
counts \(b_j\) for every \(j\in H^-\cap W\). This would give
\(B(H^-)\leq M\), a contradiction. Since GRM assigns \(g\) before \(i\),
\[
 c_i\leq a_i\leq a_g=c_g .
\]

We now bound the contributions to \(c(X)\) before, during, and after
this round. Before the round, \(k\in I^-\) and \(k\notin X\), so
\[
 c(X\cap I^-)\leq B(I^-)-b_k\leq B(H^-)-b_k .
\]
The round itself contributes \(c_i\leq c_g\). In every subsequent
pair, \(c_{i_r}\leq b_{i_r}\leq b_{h_r}\), so these pairs contribute
at most \(B(H^+)\) in total. Hence
\[
 \begin{aligned}
 c(X)&\leq\underbrace{B(H^-)-b_k}_{\text{before}}
       +\underbrace{c_g}_{\text{during}}+\underbrace{B(H^+)}_{\text{after}}\\
 &\leq B(H)-b_k+c_g\\
 &\leq 3-2b_k+B(H\cap W)+c_g\\
 &\leq 3-2b_k+M<2 .
 \end{aligned}
\]
The third inequality uses \(B(H\cap U)\leq B(U)-b_k\leq3-b_k\),
since \(k\in U\) and \(k\notin H\). The last line follows from
\(c_g\leq c(H\cap U)\), since \(g\in H\cap U\), together with \(b_k>1\)
and \(M<1\).

Both cases contradict \eqref{eq:xlarge}. Thus \(C_{\max}\leq5\) when
\(\OPT=3\). Restoring the original time units gives
\(C_{\max}\leq\frac53\,\OPT\), which proves \paperref{Lemma}{lem:two}.
\hfill\hyperref[lem:two]{\(\square\)}

\clearpage
\section{A strict bound for finite instances with at least three shops}\label{app:strict}
\setlength{\abovedisplayskip}{6pt plus 2pt minus 2pt}
\setlength{\belowdisplayskip}{6pt plus 2pt minus 2pt}
\setlength{\abovedisplayshortskip}{0pt plus 2pt}
\setlength{\belowdisplayshortskip}{4pt plus 2pt minus 2pt}

Suppose \(m\geq3\) and \(\OPT>0\). Even when processing times may be
zero, the makespan of GRM on every finite instance satisfies
\[
 C_{\max}<\left(2-\frac1{2m}\right)\OPT.
\]
The key is to count the jobs that can start a positive-length second
operation at time zero. Each such job must satisfy \(a_j=0<b_j\).
If equality held in the approximation bound, an optimal schedule would
require at least \(m\) such jobs, whereas the GRM assignment would
allow at most \(m-1\).

\begin{proof}
\proofreturn{par:limit}
Suppose equality holds and rescale time so that \(\OPT=2\).
Then \(C_{\max}=4-1/m\). Since GRM is optimal for \(n\leq m\), we may
assume \(n>m\). As in \paperref{Theorem}{thm:guarantee}, let \(i\) be a shop
that finishes last, \(k\) a critical job in that shop, and
\(x=\min\{a_k,b_k\}\).

\lead{What equality implies for the loads}
By~\eqref{eq:improvement}, \(D,P\leq2\), and \(x\leq P/2\leq1\),
\[
 4-\frac1m=C_{\max}
 \leq D+\left(1-\frac1m\right)P+\frac{x}{m}
 \leq 2+2\left(1-\frac1m\right)+\frac1m=4-\frac1m.
\]
Both inequalities must be equalities. In particular, \(x=1\).
Since \(a_k+b_k\leq2\), we have \(a_k=b_k=1\).
The proof of \paperref{Theorem}{thm:guarantee} now gives
\[
 B_i\geq C_{\max}-1=3-\frac1m,\qquad
 B_h\geq C_{\max}-2=2-\frac1m\quad(h\ne i).
\]
These \(m\) lower bounds sum to \(2m\), and the total second-stage
load is at most \(m\OPT=2m\). Equality must hold in every bound. In
particular, \(B_i-B_h=1\) for every \(h\ne i\).

\lead{An optimal schedule requires at least \(m\) jobs with \(a_j=0<b_j\)}
The \(m\) second machines must complete \(2m\) units of work in two
time units. Every one of them must therefore work continuously from
time zero. In each shop, the first job with \(b_j>0\) must have
\(a_j=0\).

\lead{The GRM assignment allows at most \(m-1\) such jobs}
First consider shop \(i\). By~\eqref{eq:split} and \paperref{Lemma}{lem:split},
\[
 y_j\leq b_j\quad(j\in J_i),\qquad
 \sum_{j\in J_i}y_j=C_{\max}-1=B_i=\sum_{j\in J_i}b_j.
\]
Equality of the sums implies \(y_j=b_j\) for each \(j\in J_i\).
By \paperref{Lemma}{lem:split}, we also have \(b_j=y_j\leq P-x=1\).
If any job in this shop satisfied \(a_j=0<b_j\), Johnson's rule would
place it before \(k\). It would then contribute \(y_j=a_j=0<b_j\),
a contradiction. Thus shop \(i\) receives no such job.

Now consider the list that GRM uses to form the groups, sorted by
nonincreasing first-stage processing time. \emph{Locate the last job
in this list with \(b_j>0\)}, and let \(r\) be the index of its group.
Suppose shop \(i\) receives a job with zero second-stage processing
time in round \(r\), and let \(h\) be the shop that receives the job
we located. No later round changes any second-stage load. Thus, at the
end of round \(r\), the load difference is already \(B_i-B_h=1\).

In round \(r\), shop \(h\)'s load increases and shop \(i\)'s load stays
the same. At the start of the round, the difference must therefore have
exceeded \(1\). But iterating~\eqref{eq:recursive} from \(\Delta_0=0\)
gives \(\Delta_{r-1}\leq b_i^*\leq1\), a contradiction.

Consequently, the job assigned to shop \(i\) in round \(r\) has
\(b_j>0\) and hence \(a_j>0\). By the order of the groups, every job in
an earlier group has a positive first-stage processing time. Every job
in a later group has zero second-stage processing time. Only the remaining \(m-1\) positions in group \(r\) can accommodate
jobs with \(a_j=0<b_j\). This contradicts the requirement of at least \(m\) such
jobs in an optimal schedule.
\end{proof}

\end{document}